# Investigation of Electrical Injection Locking in Semiconductor Frequency Combs to Improve Frequency Stability Performance

M. Faye, T. Steshchenko, F. Du-Burck and V. Roncin.

***Abstract*— In this paper, we study electrical injection locking for semiconductor frequency combs stabilization. Mode-locked laser diodes (MLLD) are compact frequency combs capable of linking the microwave range to the optical frequency range. Controlling the degrees of freedom of these monolithic devices is essential to give them sufficient stability for their use in embedded metrology systems for high-precision measurements. Electrical injection locking is a simple method which is particularly well suited for the stabilization and the control of the comb repetition frequency ().**

**We then show that Adler's approach, used to describe the injection of electronic oscillators, can also be used to model phase-locked multimode optical oscillators. It effectively describes the frequency and noise behavior of these semiconductor lasers when they are injected by an electrical signal close to their repetition frequency.**

**This approach allows us to study an original self-injection locking technique, which consists of detecting the MLLD output signal in a fast photodiode and feeding back the resulting beat at the repetition rate to the MLLD's electrical modulation input. By controlling the self-injection delay, it is then possible to drive the repetition rate without external RF source. Analysis of the self-injection configuration shows that the spectral purity of the oscillator can be significantly improved and leads, in any case, to a more efficient optical mode locking and therefore to a more stable frequency comb.**

## I. INTRODUCTION

THIS paper presents the study of electrical injection mechanisms in compact semiconductor frequency combs (MLLD for mode locked laser diode) with the aim of controlling and stabilizing one of the two degrees of freedom offered by the comb for metrological purposes (the repetition rate ).

These mode-locked lasers have attracted great interest in the field of optical telecommunications due to their compactness, high repetition rate, low cost, low power consumption and compatibility with Photonic Integrated Circuits technology [1]. In the past, they have been studied as optical sources for very high repetition rate optical communications [2] or as a component for clock recovery at rates beyond the capabilities of electronics [3].

In particular, quantum dot (Q-dot) or quantum dash (Q-dash) Fabry-Perot (FP) lasers that allow passive self-locking of optical modes have been widely studied for their low amplitude and phase noise properties [4, 5], and their ability to generate short pulses with high repetition rates, typically ranging from a few GHz to around a hundred GHz [6, 7]. The repetition rate corresponding to the beat frequency is fixed by the round-trip time in the cavity. The width of the beatnote at is determined by the phase correlation between the longitudinal optical modes taken two by two and thus constitutes one signature of the mode locking [8].

The usually used structure in the realization of these components is based on a cavity with two sections, one gain section and one saturable absorber section [9, 10]. However, components based on a single-section structure that exhibit fewer losses lead to the generation of narrower optical modes and more regular combs [11, 12, 13].

These passive mode-locked semiconductor lasers are compatible with CMOS technologies and the development of Photonic Integrated Circuits (PIC) suitable for integrating optical signal processing functions. Depending on the level of stabilization obtained, they will naturally be of particular interest for the production of compact metrological devices, both in the optical and in the microwave domain [14]. The integration of combs on chip may be use as ultra-stable frequency reference, essential for on-board measurement systems (GNSS navigation, geodesy, etc.) such as portable atomic clocks [15], LIDAR, high speed dual comb spectroscopy or astronomical spectrograph calibration [16]. In spectroscopy, we can mention the synthesis of low-noise, long-term stable microwave and THz frequencies for radar and deep-space navigation [17].

Semiconductor frequency combs based on monolithic optical cavities naturally exhibit a coupling between optical frequencies and microwave frequencies, both of which are subject to fluctuations of the cavity optical length. This difficulty will likely be overcome for future generations of integrated combs, based on a silicon nitride micro-resonator coupled to a laser diode. These components offer the possibility of decoupling the two degrees of freedom by controlling

This work was supported by the LABEX Cluster of Excellence FIRST-TF (ANR-10-LABX-48-01), within the Program "Investissements d'Avenir” operated by the French National Research Agency (ANR).

All Authors are with « Laboratoire de Physique des Lasers », CNRS UMR-7538, USPN, 99 av. J.-B. Clément, 93430 Villetaneuse, FR (Current adress of T. S.: Laboratoire Kastler-Brossel, Sorbonne Université, Campus P. et M. Curie 75005 Paris, France).
Corresponding author, vincent.roncin@univ-paris13.fr / +33-149-403-382.

individually the optical frequency and the length of the cavity [18].

It is known that semiconductor laser diodes are subject to numerous disturbances that alter their operation and performance. Relaxation oscillations, carrier-induced noise and thermal effects are the main sources of noise in mode-locked laser diodes that will degrade the mode-locking mechanism [19, 20].

These disturbances are then observed on all optical modes () through amplitude (RIN) or frequency noise, but also on the beat frequency of the optical modes, corresponding to the repetition rate of the comb (). The stabilization of these devices is achieved by controlling both the optical frequencies and the radio frequencies (RF) generated by the comb via the beatnote between optical modes. For instance, the comb may be stabilized by implementing external controls via the two main parameters influencing the mode-locking operation which are current and temperature. Another way of stabilization which is particularly well adapted to semiconductor devices is the injection locking.

In both the RF and optical domains, injection locking methods are particularly effective for transferring the stability of an external reference source to the oscillator. In particular, optical injection gives the target laser the spectral properties of the master laser [21]. It has been shown that low power optical injection of a MLLD comb mode by a stabilized laser allows transferring the stability and spectral purity of the source to the injected mode. A reduction of the width of optical modes and a stabilization of the optical frequency are also observed, without disturbing the spectral composition of the comb [22]. On the other hand, electrical injection locking of MLLD has been also demonstrated for the repetition frequency stabilization of passively mode-locked semiconductor lasers [23] and recently to lock both the offset and the repetition rate of dual-comb QCL in the terahertz region [24, 25].

In this article, we study the effects of electrical injection on one of the two degrees of freedom of the comb. To do this, we present in section II, the operating regimes of the comb in the optical and microwave domains favorable to the comb stabilization by electrical injection locking. In section III, we model the electrical injection of MLLDs using classical models historically developed for microwave oscillators injection locking. We show that the equivalent RF oscillator (ERFO) model is particularly well adapted and allows us to represent with high fidelity the different behaviors observed experimentally in the case of electrical injection of the MLLD by an external reference oscillator. Addition of noise in the model allows us to predict the behavior of both and its linewidth. We then adapt this model to the electrical self-injection technique consisting of looping the beatnote at extracted from a high-speed photodiode, on the RF input of the MLLD. Although this technique, similar to optoelectronic oscillators, has been little studied in this type of laser, it proves to be particularly well suited to ERFO, offering the possibility of controlling the repetition frequency thanks to the reinjection phase. In section IV, we compare the modelling with experimental results. Considering the results obtained with electrical injection and in particular electrical self-injection, we discuss the possibilities offered by this technic to stabilize the MLLD frequency comb. Finally, section V summarizes our essential results and two appendixes give some elements about Adler’s approach and some details of calculation of the frequency variation associated with phase shift in self-injection.

## II. MLLD CHARACTERISTICS

Laser diodes in the Fabry-Perot configuration allow for longitudinal multimode lasing operation. When the nonlinearities in the active layer are sufficiently strong, it is possible to produce phase locking of the optical modes and pulsed operation. This locking behavior is achieved by mutual injection locking of the modes starting from the most intense one whose components from the four-wave mixing are also the most intense [26]. We thus have a frequency comb whose phase relationship between the optical modes is constant but unstable. The theoretical description of the comb generated by the MLLD is a set of stable and well-determined optical frequencies, each component of which being characterized by an optical frequency , with $n$ the mode number in the comb:

In Eq. (1), represents the frequency of the narrowest mode of the comb taken as mode $n = 0$ and , its repetition rate [12]. The fluctuations of are due both to those of which move the entire comb and to those of (jitter) which vary the gap between the teeth of the comb [27]. The comb has two degrees of freedom and its complete stabilization requires controlling both and [14].

The laser studied is a single-section Fabry-Perot laser diode whose optical modes are passively phase-locked thanks to the strong nonlinearities in the active layer. The semiconductor hetero-structure has been grown thanks to gas source molecular beam epitaxy (GSMBE) on a S-doped (100) InP substrate at III-V lab [28]. The active core consists of 6 InAs Q-Dashs layers stacked within GaInAsP injector quantum well emitting at 1.55 µm. The ridge waveguide laser has been processed by a combination of dry and wet etchings. The facets have been cleaved with a length of 4.5 mm leading to a one section Fabry-Perot laser (FP). The FP chip has been enclosed into a butterfly-type module containing a temperature probe, a Peltier cooler and a microwave V-type connector high frequency current modulation.

The operating point of the laser is fixed by its supply current and by its temperature . It determines the comb width, the linewidth of the optical modes, the precise value of the repetition rate but also, the width of the beatnote of the optical modes at .

### *A. Optical domain*

The characterization of the comb modes has been widely described in the literature and shows that for particular operating points, it is possible to observe a parabolic evolution of the mode linewidths across the comb, indicating that the laser is globally limited by fundamental noise (spontaneous laser emission noise) [29]. In this case, it is shown that the aperture of the parabola is determined by according to the formula [30, 12]:

The evolution of the optical modes linewidth in the comb is observed in Fig. 1 for two different bias currents of the MLLD. The widths are deduced from the beat with a tunable laser having a high spectral purity (~30 Hz) referenced to the ultra-stable metrological reference REFIMEVE [31] by means of a transfer cavity [32].

In Fig. 1, for both currents, the values of deduced from the data fitting by expression (2) only corresponds approximatively to the experimentally measured values (; for and ; for ). This discrepancy, attributed to the fact that noise is not just fundamental noise, will be discussed in a future paper.

For operating point of 200 mA, the position of the narrowest mode is close to the center of the comb whereas, for 305 mA, we observe that it is on the edges of the comb (long wavelength side).

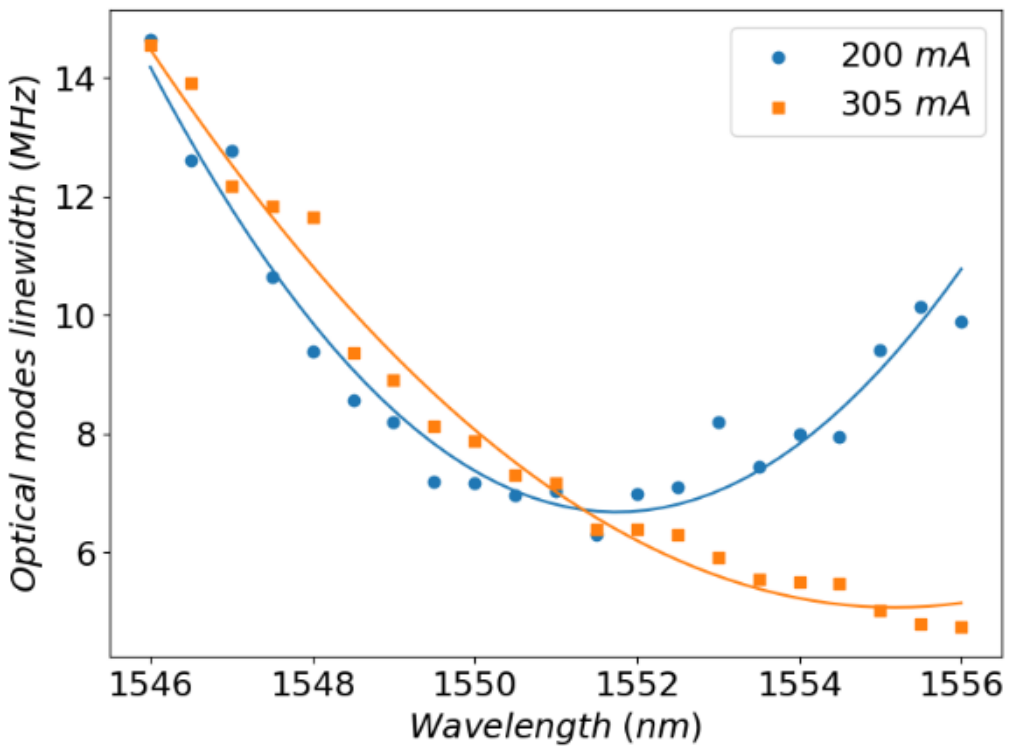

Fig.1. Evolution of the linewidth of the optical modes vs their position in the comb for two diode bias currents.

The continuous curves correspond to the parabolic fits of experimental data. The Parabolic shape reflects a behavior of the frequency comb limited by the fundamental noise (spontaneous emission).

### *B. Electrical domain*

In the electrical domain, a strong dependency of the frequency parameters with the operating point of the MLLD are also observed. This effect is illustrated in Fig. 2 by varying the supply current at a constant temperature. The fluctuations of the repetition rate is shown in Fig. 2(a). and the linewidth of the beatnote at is shown in Fig. 2(b).

For each measurement of , 16 acquisitions of the frequency spectrum at are made using an RF spectrum analyzer. Each acquisition is fitted with a Lorentzian curve, and the frequency width is calculated as the average of the widths of the 16 fits. In each case, the frequency resolution RBW is chosen to be at least 10 times smaller than , and VBW = RBW.

Two stability regions are observed in Fig. 2. One corresponds to a single beatnote at indicating a phase locking of all the laser modes (Fig. 2(c)). The minimum widths of , corresponding to the maximum of the correlation between the comb modes, is 6 kHz for = 200 mA and 318 Hz for = 305 mA. Between these two stable regions, an unstable region is observed for currents around 230 mA, in which the beatnote has two components corresponding to a competition between two combs with different repetition rates (Fig. 2(d)).

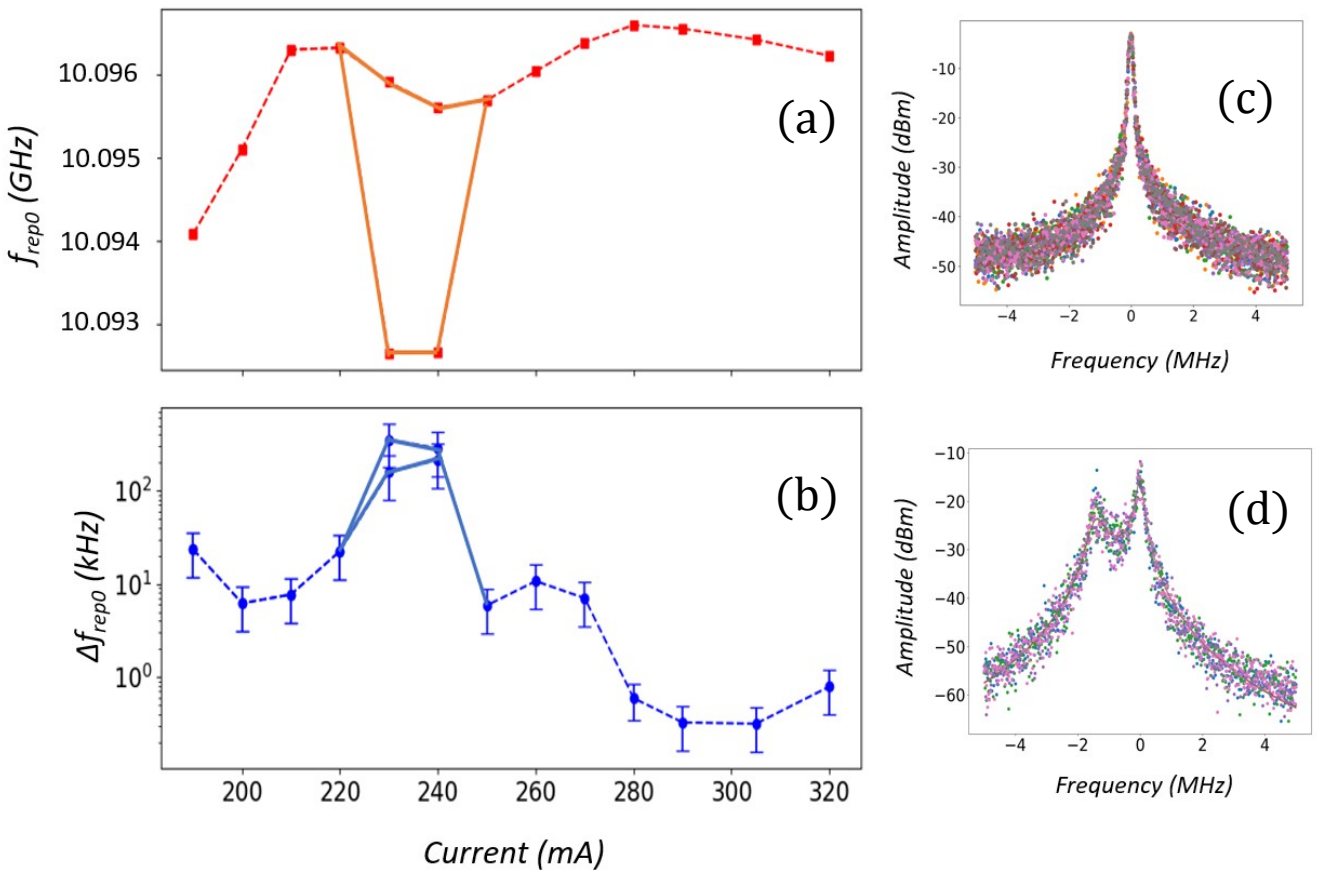

Fig. 2. Stable and unstable operation of the frequency comb.

(a) and (b) respectively represent the repetition rate and its linewidth $\Delta f_{rep}$ as a function of the current (= 22.9°C). Two different operating points are observed: stable with a narrow beat for = 305 mA (c), and unstable with the coexistence of two combs and a split in two beatnote for = 230 mA (d).

## III. Model of the Equivalent RF Oscillator

The MLLD is a frequency comb with two electrical inputs, one for the DC supply current and the other for modulation consisting of an input connector and a microstrip line adapted to 50 Ohm at . The beating of all modes at is obtained by connecting the output optical fiber to a high-speed photodiode. This configuration of the MLLD associated with a photodiode can be considered as an equivalent RF oscillator (ERFO) whose frequency can be controlled by the electrical signal applied to the modulation input of the laser. This point of view will be adopted in the following. This simplification, which we will justify later, will allow us to study the electrical injection locking of the comb by an external RF oscillator using an electrical injection model of the ERFO.

We will rely in particular on the model established by Adler in 1946, which gives an equation making it possible to determine the locking range and the phase shift of a resonant circuit oscillator injected by an external signal of low amplitude and a frequency close to its free running one [33]. The Adler equation has been shown to be of more general scope and can be applied at least as a first approximation in many cases, for example, for the optical injection of lasers [21].

This paper shows that the Adler approach provides an efficient description of the behavior and frequency noise of the ERFO injected by an electrical signal. In particular, we study the self-injection situation which consists of looping the output signal of the ERFO back to its input, i.e. returning with a delay controlled by the length of the loop the signal from the photodiode to the modulation input connector of the MLLD. This approach allows us to consider stabilizing the MLLD repetition rate without requiring an external RF source. The analysis of the self-injected ERFO based on the Adler equation enables us to study the stability and spectral purity of the oscillator, particularly for degraded operating points of the MLLD.

## *A. Modelling of Electrical Injection locking*

### *1) Adler’s Model for Injection*

Adler's approach for injecting an RF oscillator is recalled in Appendix 1. When the oscillator is locked to the injection signal, we deduce from Eq. (A3) that the injection frequency controls the phase shift between the injected oscillator () and the injection signal ():

is the frequency of the free oscillator and represents half the width of the locking range, directly proportional to the amplitude of the injection signal (Eq. (A2)). At the limit of the locking range, this phase shift reaches ±90° and the oscillator unlocks.

The continuous curve in Fig. 3 represents the phase shift as a function of the frequency difference given by Eq. (3) for = 75 kHz. The points are the measurements taken during the experiment (see Sect. IV).

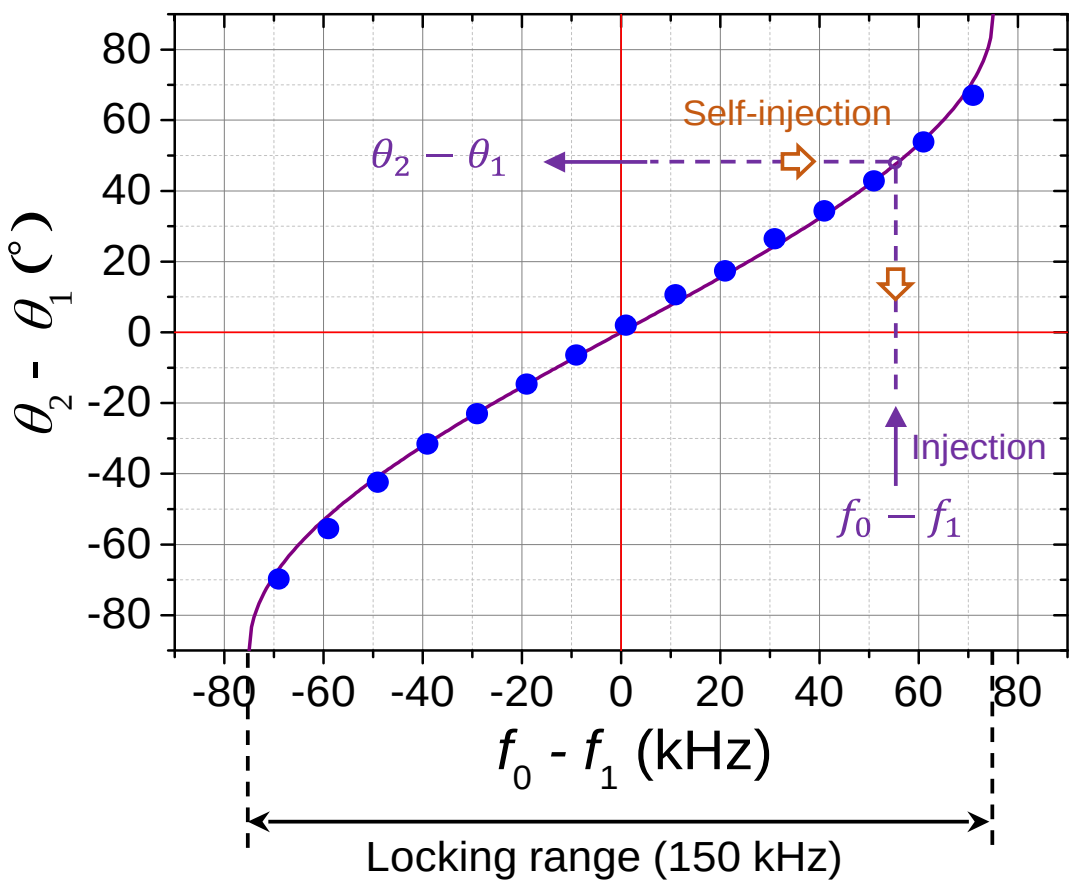

Fig. 3. Relationship between injection frequency and phase shift between the oscillator signal and the injection signal (weak injection).

The continuous curve is plotted with Eq. (3) for = 75 kHz. When the oscillator is injected, the frequency deviation drives the phase shift (thin arrows). On the other hand, in the case of self-injection, the phase shift is driven by the delay in the loop which imposes the frequency of the oscillator (wide arrows). The dots represent the experimental data recorded for the operating point of the comb defined by = 305 mA, = 22.9°C and for an injection power = -14 dBm for which we have a locking range of = 150 kHz.

We will rely in the following on the Adler model to analyze the behavior of the injected ERFO. The principle of this is given in Fig. 4(a). The MLLD generates a frequency comb with repetition rate . The precise value of this frequency is determined by the operating point of the laser defined by its supply current and its temperature (see. Sect. IV). The ERFO signal is obtained at the output of a fast photodiode on which the beating of all the optical modes of the comb is carried out and filtered around the frequency .

The injection signal of frequency close to is applied to the RF input connector of MLLD to achieve “hybrid mode locking” of the laser [34]. When the frequency is locked, the MLLD repetition rate copies (). We then observe at the output of the photodetector a signal of frequency , phase shifted by with respect to the injection signal. The injected ERFO corresponds to the part of the setup between the laser modulation input and the output of the filtered photodiode around 10 GHz (in the dotted rectangle in Fig. 4).

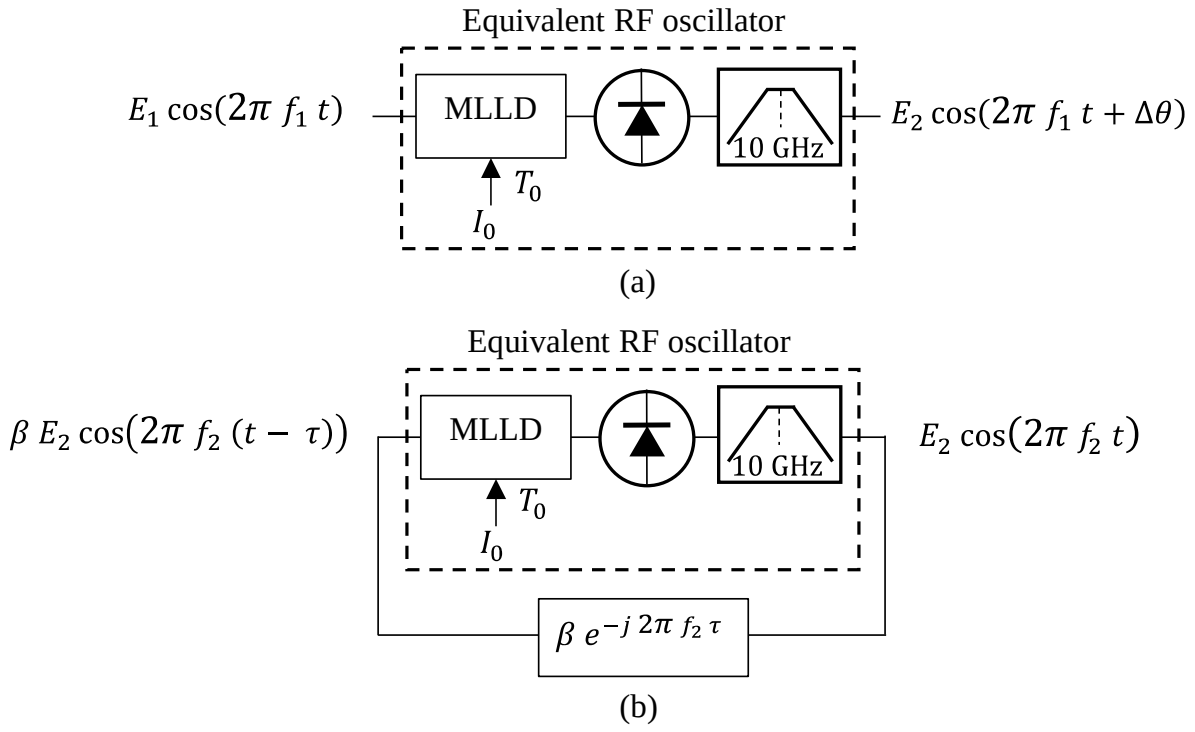

Fig. 4. Schematic diagram of the “Equivalent RF Oscillator” (ERFO).

(a) The ERFO consists of the MLLD followed a fast photodetector that provides the oscillator output signal around 10 GHz. The injected electrical signal from an external oscillator of amplitude $E_1$ is applied to the RF input connector of the MLLD. (b) In the case of self-injection, the output signal of the ERFO is looped back to its input with a delay and an attenuation .

### *2) Strong Injection regime*

The Adler equation can be extended to the case of strong injection where the amplitude of the injection signal is no longer negligible compared to that of the oscillator. We then find that the locking range is no longer simply proportional to the amplitude of the injection signal.

In Fig. 5, we plot the evolution of the width of the locking range vs. the square root of the injected power for two operating points studied during our experiments (see Sect. IV). The low injection situation that we model by the Adler equation corresponds to the linear part of the curves for which we have where and are the upper and lower locking limit frequencies.

From Fig. 5, low injection corresponds to injected power . For higher powers, we deviate from this regime. The continuous curves are a fit of the experimental data using expression (A6) from Appendix 1 with . It should be emphasized that the values of and deduced from these adjustments have no physical reality. They represent an effective quality factor and an effective power of the free oscillator which are parameters for this model.

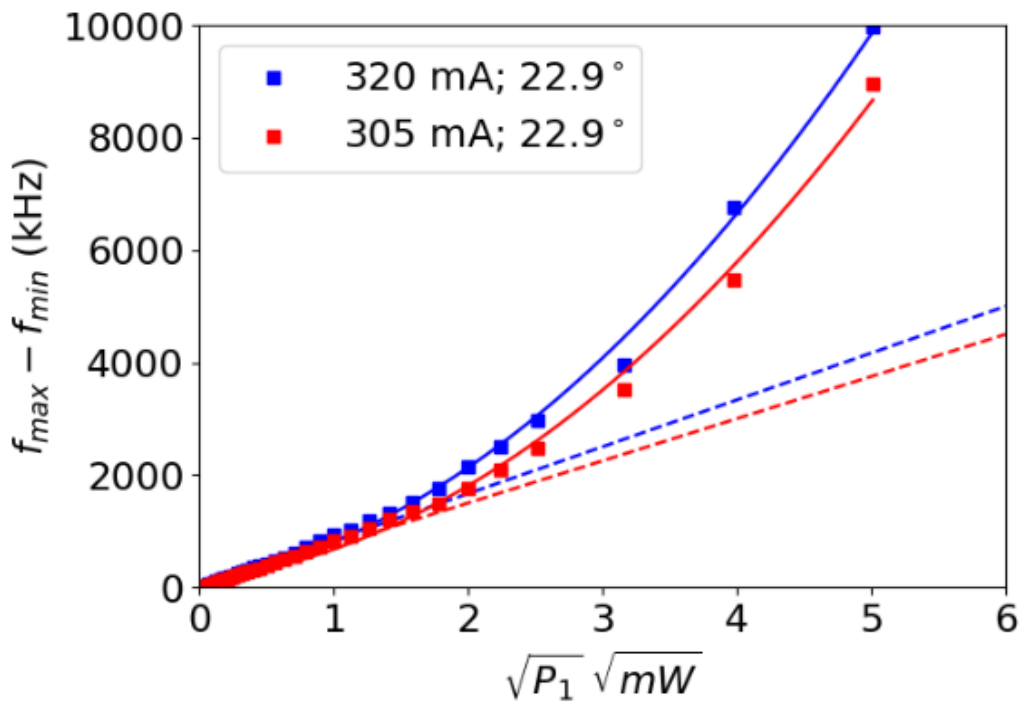

Fig. 5. Width of the locking range as a function of the square root of the injected power.

Data is collected for operating points (a) = 305 mA, = 22.9°C and (b) = 320 mA, = 22.9°C. The Adler equation describes the linear part of the evolution. In this case we have (a) = 825.8 -19.0 and (b) = 914.2 -12.8 where is in kHz and in mW (dashed lines). The solid curves are fits to the experimental data by expression (A6) with . The parameters resulting from the adjustments are: (a) = 1909, = 33.5 mW; (b) = 1565, = 35.1 mW.

#### *3) Self-Injection locking*

Self-injection consists of looping the ERFO output signal back to its RF input by controlling its phase and amplitude (Fig. 4(b)). Whereas for external injection, the frequency difference between the free injected signal at and the external signal at determines the phase shift between the injected oscillator and the injection signal (“Injection” with thin arrows in Fig. 3), in the case of self-injection, it is the phase shift which controls the frequency of the looped ERFO. This behavior is also represented in the characteristic of Fig. 3 (“Self Injection” with wide arrows in Fig.3).

It is experimentally observed that the self-injection of the ERFO only leads to stable operation of the oscillator in low injection regime (), which makes it possible to model self-injection locking with the Adler approach which, as seen in the previous paragraph, remains linear in this regime.

Appendix 2 details the theoretical determination of the evolution of as a function of with where $n$ is an integer. Consequently, represents a delay corresponding to a phase shift equal to . The lines in Fig. 6 are the theoretical graphs plotted for the cases , (Fig. 6(a)) and , (Fig. 6(b)), corresponding to two situations implemented experimentally (see Sect. IV). The red dashed parts of the curves correspond to phase shift values which would lead to unstable behavior such as unlocking in the case of external signal injection. As the delay increases, the curve becomes distorted, corresponding to the graph of a multiple-valued function (Fig. 6(b)).

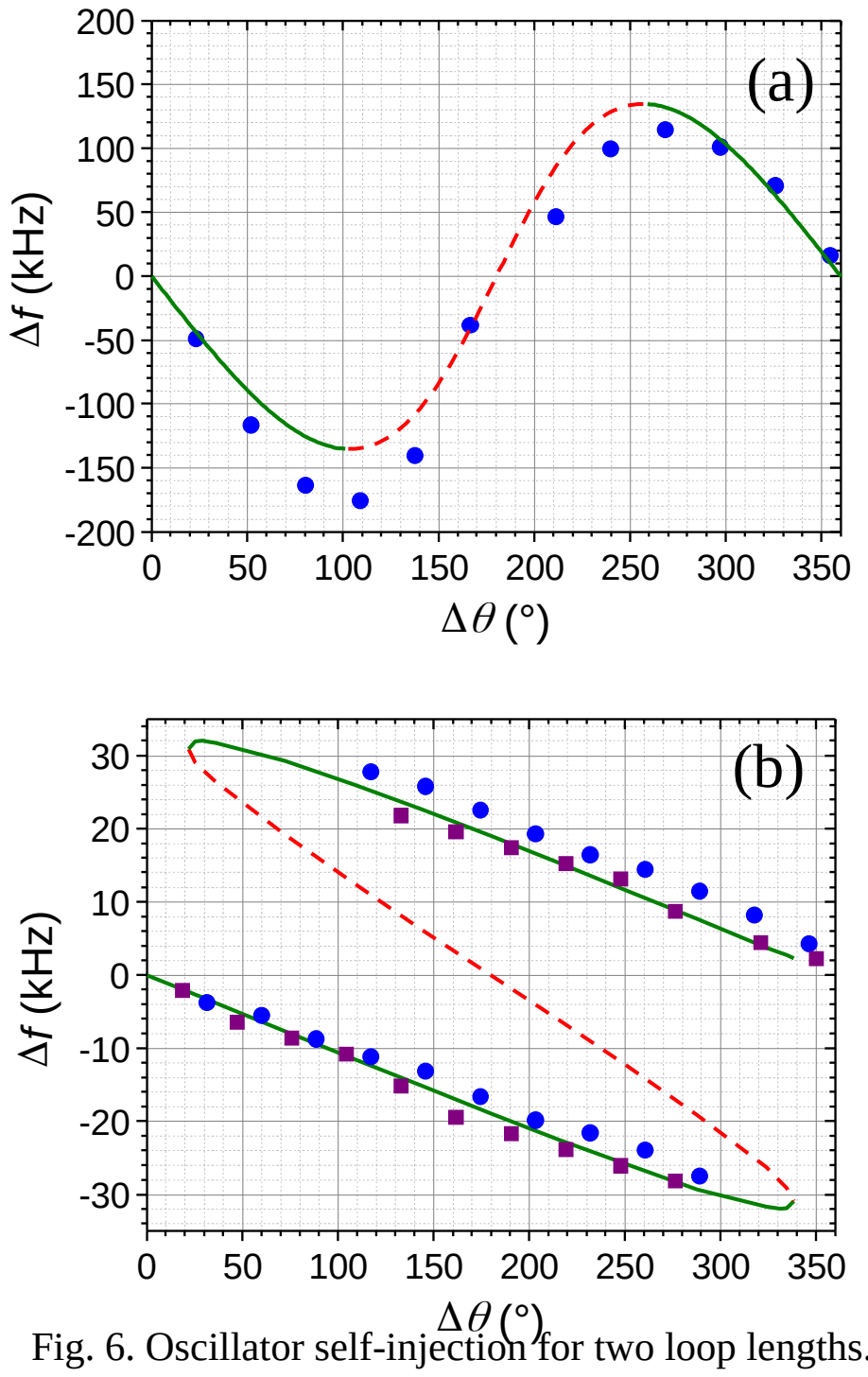

Fig. 6. Oscillator self-injection for two loop lengths.

is the frequency variation corresponding to the delay variation and represents the phase shift associated with (). The curves are plotted for (a): = 270 ns and = 135 kHz; (b): = 21 µs and = 32 kHz. The red dashed parts of the curves correspond to operating points that would be unstable for the injection of an external signal and those in solid green line to operating points that would be stable. The points represent the experimental values of measured for the comb operating point defined by = 320 mA, = 22.9°C. In (a), the injected power is = -10 dBm corresponding to = 135 kHz and in (b), = -22 dBm corresponding to = 32 kHz. In the latter case, the blue circles and purple squares correspond to two series of measurements taken under the same conditions.

### *B. Noise calculation and linewidth modelling*

#### *1) Noise transfer function of injection locking*

The noise of the injected oscillator is calculated as that of the equivalent phase-locked loop [35]. We consider the case of the oscillator locked to the input frequency. We have and the phase shift of the output signal with respect to the input signal is given by Eq. (3). Signals are assumed to fluctuate around their mean values: , , , , . These quantities are related to each other by the Adler equation (Eq. (A1) of Appendix 1) which, for sufficiently small phase fluctuations, is linearized in the form:

Taking the Fourier transform of each member (we note as the Fourier transform of ), we deduce the expression of :

Considering that the fluctuations and are independent, we calculate the power spectral density (PSD) of the frequency noise of the output signal as a function of those of the input signal and the free oscillator :

The injected oscillator tends to copy the noise of the injection signal at low frequencies and we find the noise of the free oscillator at frequencies higher than the value .

In Fig. 7, we have plotted the shape of the (unilateral) noise PSD of the injected oscillator for white noises and in the case . In the locking range, the noise of the free oscillator is converted into white phase noise (“Injection” thin arrows in Fig. 3), which leads to a PSD evolving in , limited in low frequency by the noise of the injected signal . For example, in Fig. 7 we have plotted the « -line » [36] which shows that the emission line of the injected oscillator reproduces the injection signal, i.e. a Lorentzian shape of width at FWHM associated with the white noise [37].

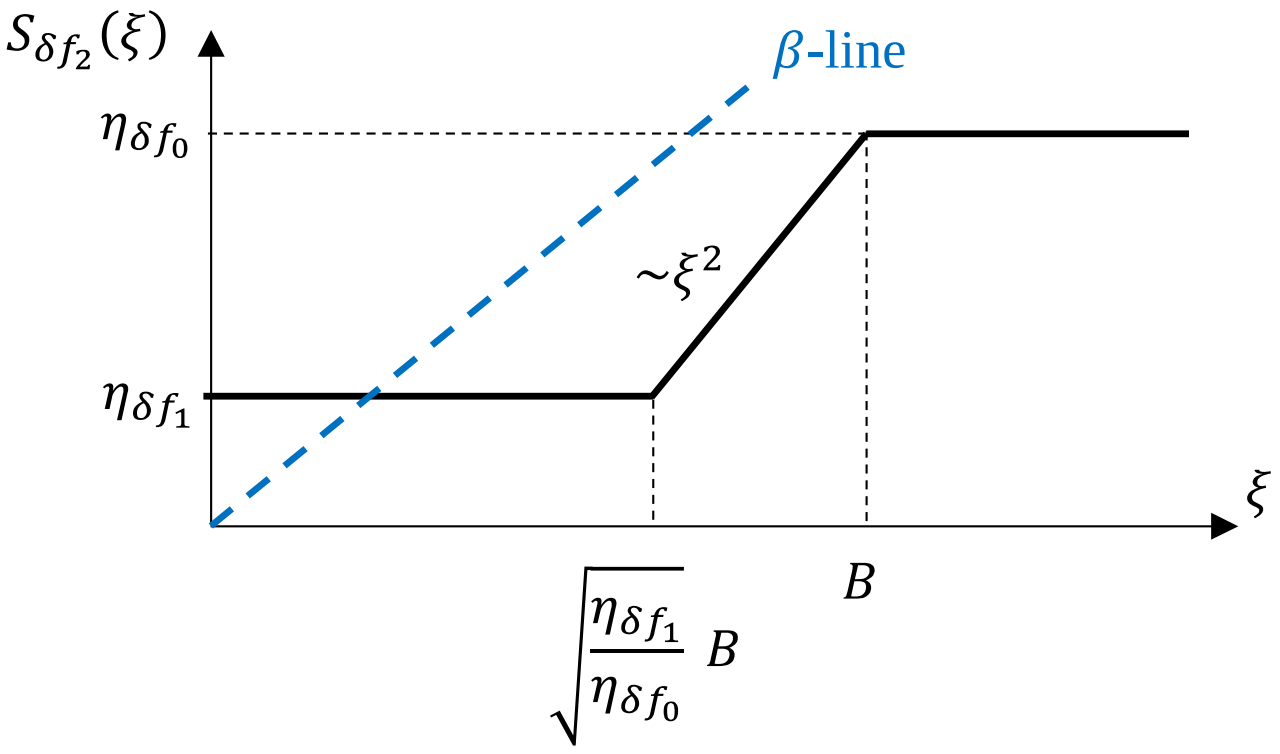

Fig. 7. Shape of the noise PSD of the injected oscillator at its resting frequency .

The injected oscillator copies the noise of the injection signal at low frequencies. The shape and the linewidth of the injected oscillator signal will be defined by the noise components at frequencies below the intersection of the PSD with the β-line. In the case represented here (white noise frequency), the line shape of the injected oscillator will be a Lorentzian shape with the same width as the injection signal.

### *2) Self-Injection noise behavior*

In the case of self-injection, the phase fluctuations of the oscillator output signal are reinjected at its input with a delay (Fig. 4(b)):

from which we deduce

By introducing this expression of into Eq. (7) and taking into account Eq. (A7) of Appendix 2, we calculate the expression of , which allows us to deduce the relationship between the PSD of and that of . In particular, for a white noise , we find

In Fig. 8, we plot the PSD of noise given by (12) normalized by for different values of the phase shift driven by the delay for the case and (corresponding to Fig. 6(a)). We recall that with and .

When the values of the phase shift correspond to the green curves of Fig 6(a) and a stable behavior of the self-injection from 0 to 90°, we observe a decrease in the noise PSD of at low frequency. On the contrary, for the values higher than 90° corresponding to the red part of the curve in Fig. 6(c), we observe an increase in the noise PSD. This behavior is naturally reflected in the width of the self-injected oscillator. We have also plotted in Fig. 8 the « -line » which clearly shows that the shape and width of the self-injected oscillator signal are determined by the low-frequency white noise of the PSD. By expanding to order 2 at , we find the FWHM width of the Lorentzian line emitted by the self-injected oscillator:

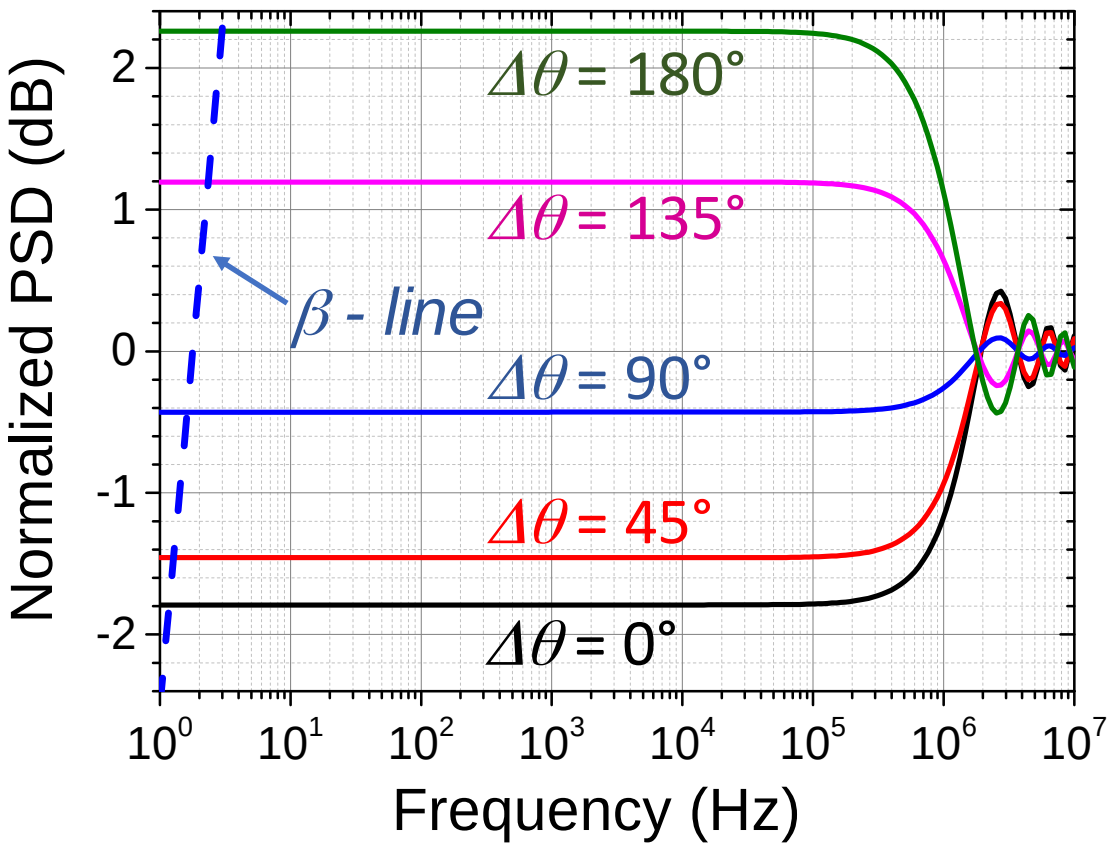

Fig. 8. Self-injected oscillator noise PSD normalized by the free-running oscillator noise.

The curves are plotted for the case = 270 ns and = 135 kHz. The noises of the free-running oscillator and the injection signal were assumed to be white frequency noises. At high frequencies, we find the noise of the free-running oscillator. At low frequencies, we observe an increase or a decrease in the noise of the oscillator depending on the reinjection phase, controlled by the delay introduced by the loop. The minimum noise is reached for an in-phase injection ( = 0) and the maximum for an out-of-phase injection ( = 180°). Note that the β-line cuts the oscillator noise PSD in this region. It is therefore the low-frequency noise level that determines the shape and width of the self-injected oscillator signal.

We show in Fig. 9 the broadening of the ERFO emission line normalized to its free running width, as a function of the half width of the locking range which is proportional to the level of the reinjected signal. We confirm that the minimum width of the self-injected ERFO signal is obtained when the length of the loop leads to a phase shift equal to an integer multiple of 360° and the reinjection is in phase with the oscillator signal (). It is also noted that linewidth reduction is increased when the locking bandwidth (proportional to the reinjected power) is high and for longer loop lengths (longer time delays in the loop). On the contrary, when the length of the loop leads to a phase shift equal to an odd integer multiple of 180°, the maximum broadening of the signal is observed.

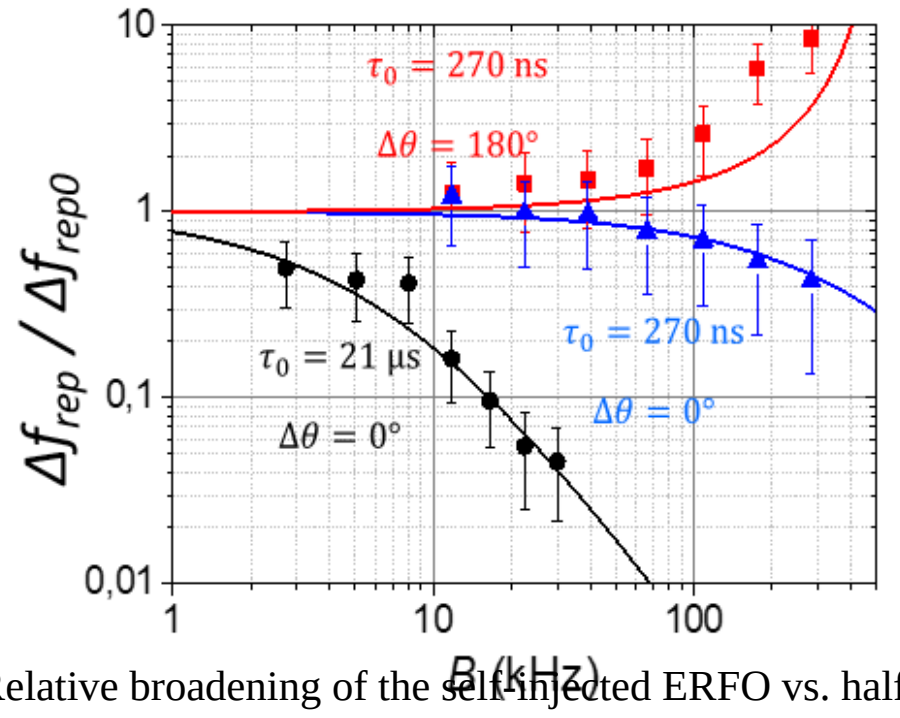

Fig. 9. Relative broadening of the self-injected ERFO vs. half width of the locking range ( is the FWHM width of the free oscillator).

The width of the free oscillator signal is = 233 Hz. The continuous curves are calculated by Eq. (13) for = 270 ns and = 21 µs. The maximum width of the self-injected ERFO (red curve) is obtained for a phase-opposite reinjection ( = 180°) and its minimum width (blue curve) is obtained for an in-phase reinjection ( = 0°). In this case, increasing the delay leads to a greater narrowing of the oscillator line (black curve). The experimental points are measured for the comb operating point defined by = 320 mA, = 22.9°C. The increase in the delay of = 270 ns to = 21 µs is obtained by adding a 4.2 km long fiber coil.

## IV. ELECTRICAL INJECTION: EXPERIMENTAL RESULTS

### *A. stabilization by external injection locking*

The experimental setup for the study of the electrical injection of the ERFO is depicted in Fig. 10. A 10 GHz source (Hittite HMC-T2220) is connected to the RF input of the laser. The laser output is sent into an optical spectrum analyzer (OSA) and a fast photodiode (HP 83440 with a bandwidth of 32 GHz). The beatnote of optical modes at is amplified by two amplifiers (ZX60 60-06203ALN+ from mini-circuit, 6-20 GHz bandwidth) and sent into a power splitter followed by an electrical spectrum analyzer (ESA).

For characterising the electrical injection of the ERFO by the external RF oscillator (), the output of the latter is divided into two. One is sent to the ERFO and the other is sent to an adjustable delay (10 GHz adjustable delay line ARRA 9428B) and then in a frequency mixer. The beatnote at which is locked to the RF injection signal () is sent to the mixer (Avantek DBX158M) and the phase difference is derived from the DC component at the mixer’s output. For this characterisation, a delay line is adjusted to get a zero-phase shift when is locked at , the frequency of the free running ERFO.

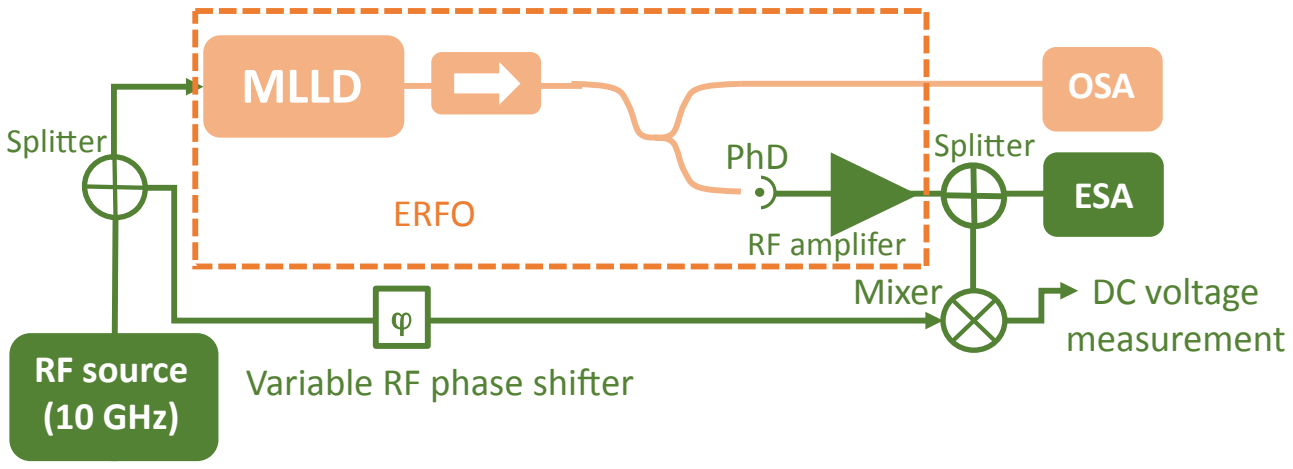

Fig. 10. Setup for studying the electrical injection of the semiconductor frequency comb.

MLLD: Mode-Locked Laser Diode; ESA: Electrical Spectrum Analyzer; OSA: Optical Spectrum Analyzer; PhD: Photo Diode. The part of the setup corresponding to the ERFO is circled in dotted lines.

Fig. 11 shows the evolution of the spectrum recorded on the ESA around the repetition rate of the free laser ( = 10.096 GHz) according to the frequency of the injection signal applied to the RF input of the laser. A behavior similar to that of an injected electrical oscillator is observed. When the frequency of the injection signal is increased from frequencies below the lower limit of the locking range (, we observe the phenomenon of "frequency pulling" as well as the appearance of new components at frequencies higher than . When the injection signal enters the locking range, the different components merge together to form a single component reproducing the spectral characteristics of the injection signal. When the injected frequency becomes higher than the upper limit of the locking range (), the injection unlocks and we observe a behavior symmetrical to the previous one, the “frequency pulling” letting new components appear at frequencies lower than . The same behavior is obtained when we decrease the frequency of the injection signal from frequencies higher than .

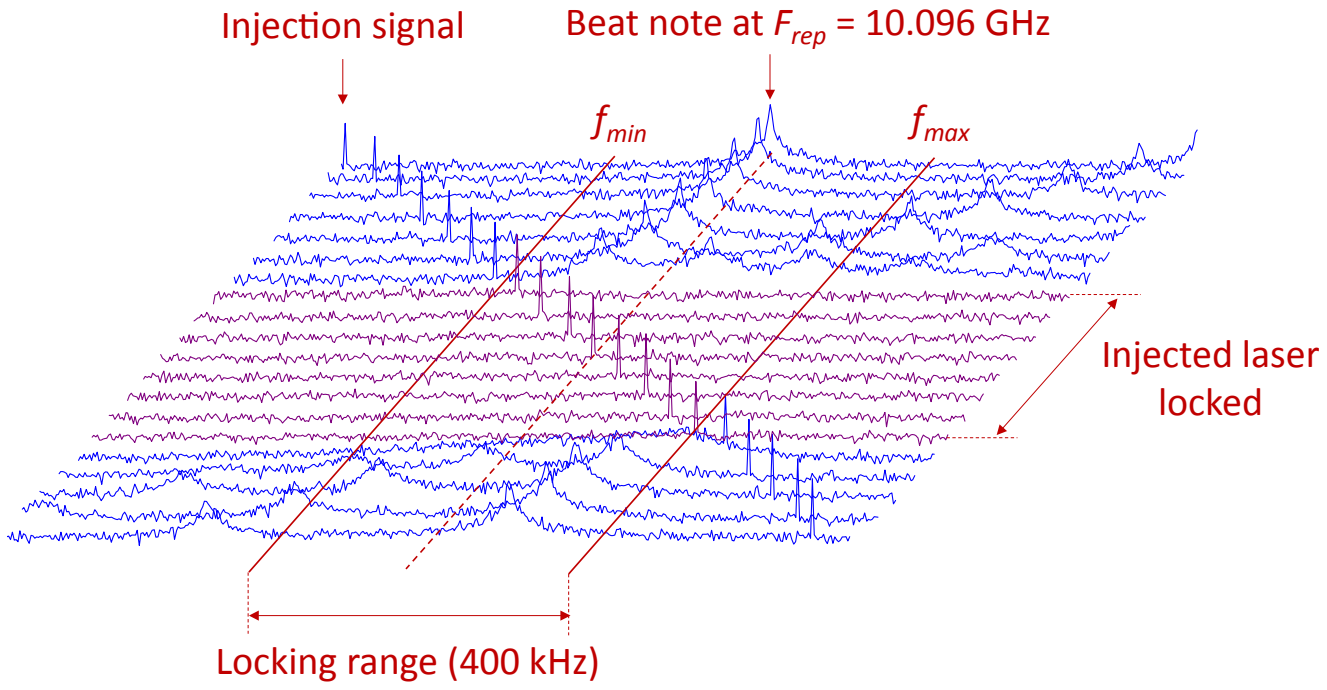

Fig. 11. Evolution of the RF spectrum around with the injected frequency.

Fig. 3 shows the phase shift observed between the signal measured at the output of the photodiode and the injected RF signal, for the operating point defined by and and for the injected level . The width of the locking range is then (Fig. 5). There is excellent agreement with the evolution predicted by the Adler’s model for .

Fig. 12 shows the improvement of the spectral characteristics of the injected oscillator both in the short term (spectral purity) and in the long term (stability) resulting from the accurate reproduction by the ERFO of the spectral characteristics of the injection signal.

The output signal of the ERFO measured with the ESA (RBW = 1 Hz) is in Fig. 12(a). The comparison with the free-running oscillator signal (Fig. 2(b)) shows the considerable improvement brought by the electrical injection which requires the ERFO to copy the spectral purity of the injection signal.

Fig. 12(c) gives the Allan deviation of the free and injected ERFO. For these stability measurements, the 10 GHz reference (called “#REF” in the following) is generated by a synthesizer (R&S SMF 100A) locked to a 10 MHz metrological reference (distributed by REFIMEVE [31]). The ERFO is injected electrically by another synthesizer (Hittite HMC-T2220) (called “#INJ”), which is locked to the same 10 MHz metrological reference. The “Injection signal” curve is obtained by mixing #REF and #INJ. The “free running ERFO” and “Injected ERFO” curves are obtained from the mix between #REF and free and injected ERFO respectively. We observe that the ERFO recopy the #REF stability that results in a dramatic enhancement of stability.

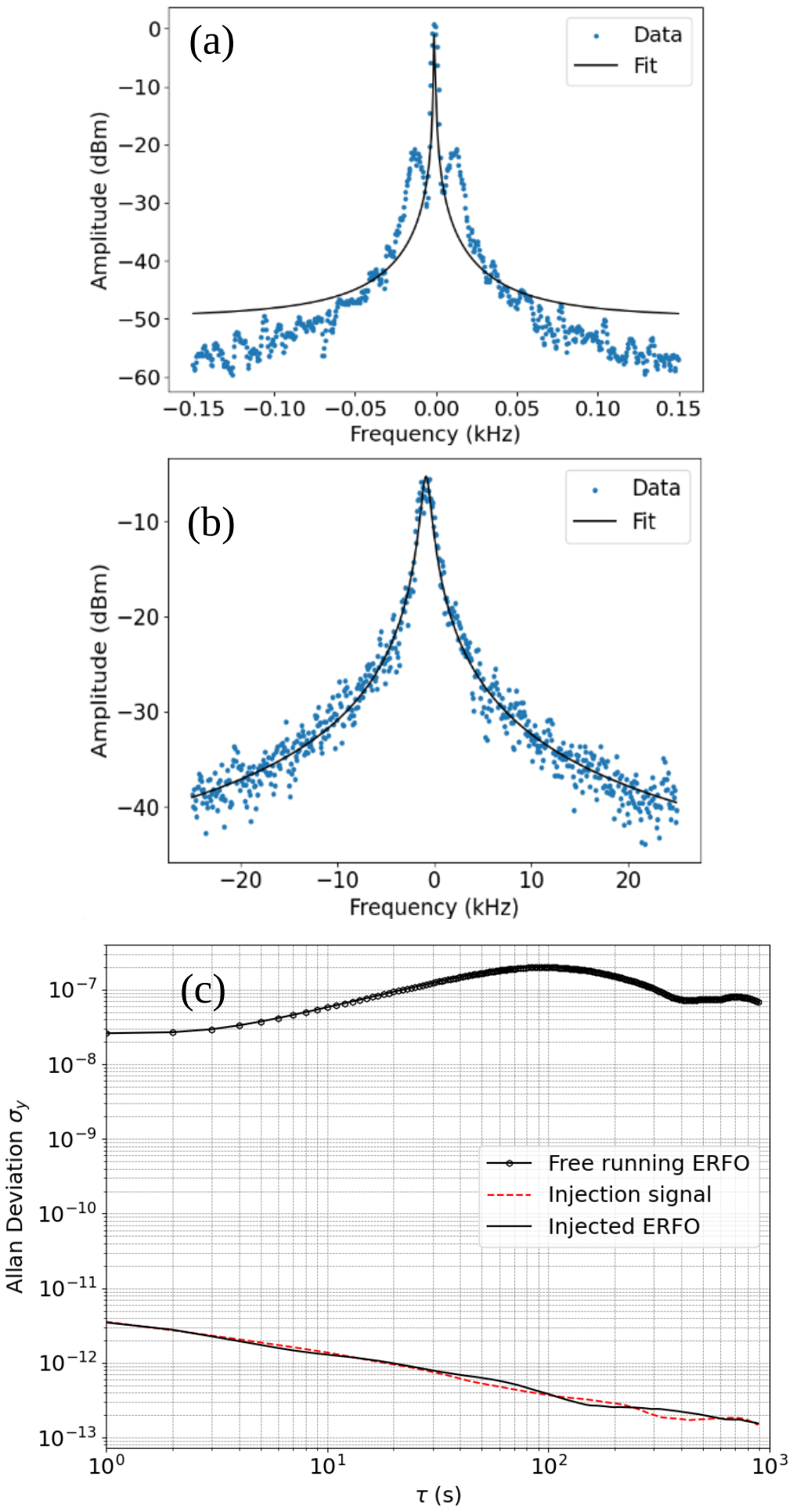

Fig. 12. Spectral characteristics of the injected ERFO

(a) Line shape of injected ERFO; (b) Line shape of free running ERFO; (c) Allan Deviation of free and injected ERFO.

The operating point of the comb is defined by and . The injected power is P = 0 dBm. The fit of the spectra gives a linewidth of 0.47 Hz in (a) (sidebands are present in #INJ) and 318.25 Hz in (b).

For weak injection, the Adler equation can effectively describe the behavior of the ERFO. Its application extends beyond the resonant circuit RF oscillators for which it was initially established. However, as noted in Sect. III (sub-Sect. A.2), it does not describe the strong injection situation. This can be seen in Fig. 13, which shows the evolutions of the limiting frequencies and of the locking range as a function of the square root of the injected power. For strong injection, in addition to having an evolution of which is no longer proportional to , we observe an asymmetry of the injection range due to a faster evolution of than of .

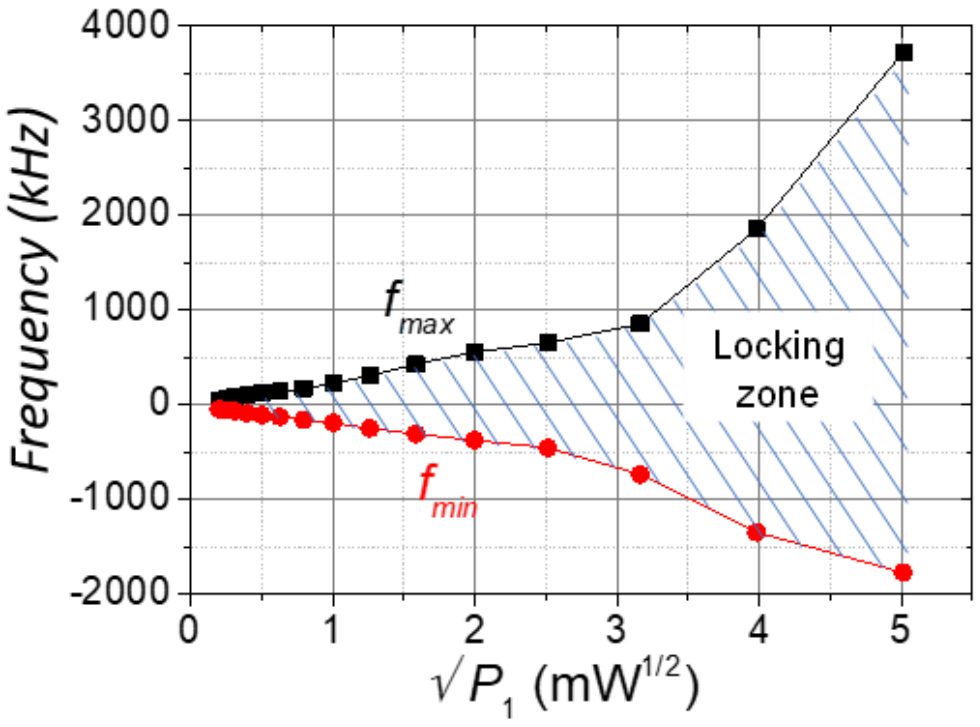

Fig. 13. Evolution of the ERFO locking range limits ($f_{min}$ and $f_{max}$) as a function of the injected level.

The linear evolution with and symmetry with respect to of the locking range is only observed for low injection, i.e., for dB, as shown in Section III (Subsection A.2).

## *B. Self-injection locking stabilization*

The self-injection of the ERFO is carried out according to the setup of Fig. 14. The signal from the photodiode is now looped back to the modulation input of the laser with controlling the re-injected level by means of an adjustable optical attenuator in front of the photodiode ( control) and controlling the re-injection phase by means of an adjustable delay line ( control).

The total delay introduced by the feedback loop is of the form where given by Eq. (5) corresponds to a phase shift equal to an integer multiple of 360° i.e., to the feedback of a signal exactly in phase, and , a phase shift adjustable between 0 and 360°. is fixed by the length of the fibers and cables as well as by the delays introduced by the components. The delay measured in our setup is = 270 ns. It can be increased to = 21 µs by adding a 4.2 km fiber coil before the photodiode.

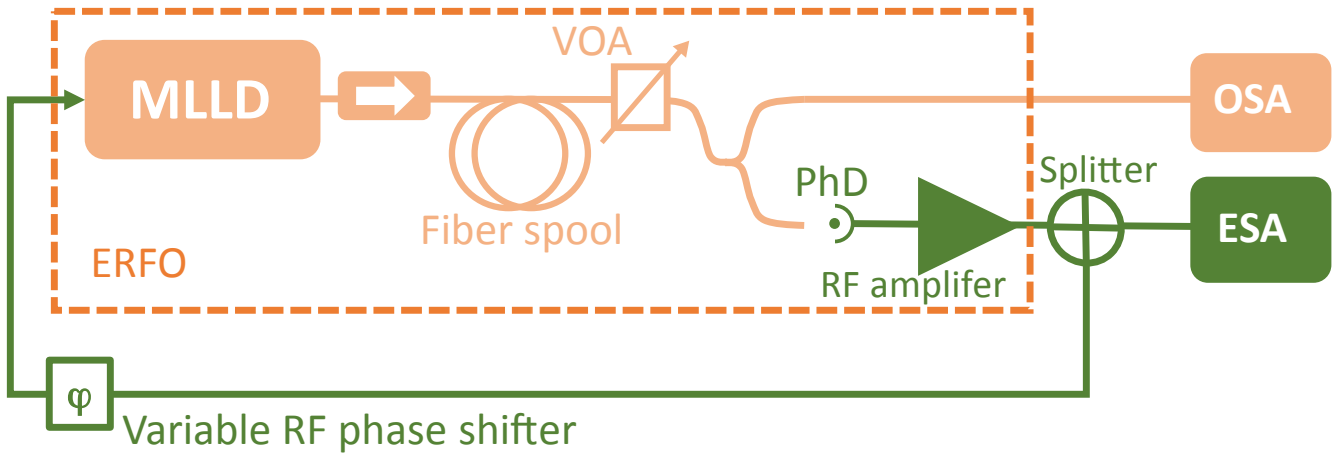

Fig. 14. Setup for studying ERFO self-injection.

MLLD: Mode-Locked Laser Diode and optical isolator; ESA: Electrical Spectrum Analyzer; OSA: Optical Spectrum Analyzer; VOA: Variable Optical Attenuator; PhD: Photo Diode. A 4.2 km fiber coil can be added to increase the delay provided by the loop. The part of the setup corresponding to the ERFO is circled in dotted lines.

As noted above, self-injection allows the oscillator frequency to be controlled by the phase shift introduced by the delay in the loop (see Fig. 3). We measured the frequency shift of the oscillator relative to its resting frequency () as a function of the phase shift set by the delay line (). These measurements are reported on the theoretical curves of Fig. 6 for the two situations (Fig. 6(a)) and (Fig. 6(b)). In both cases, we observe a very good agreement with the model.

In the first case, we note in Fig. 6(a) that the variation of the phase shift between 0 and 360° makes it possible to cover the entire locking range with a stable operation of the oscillator, even for corresponding to unstable operation in the case of injection of an external signal. This reflects the stabilizing effect provided by the self-injection on the operation of the injected oscillator.

Fig. 6(b) corresponds to the case where Eq. (A12) of Appendix 2 has three solutions, one of which being on the unstable branch (in red in Fig. 6(b)), which is now inaccessible. As a consequence, it is observed that the experimental frequency shifts are always on the stable branches of the curve (in green). Depending on the case, there are one or two values of depending on the phase shift and we observe experimentally a hysteresis when the delay is changed.

The measurement results of the evolution of the line width of the output signal of the self-injected ERFO as a function of the half width of the injection range (proportional to the injection level since ) are reported on the theoretical curves of Fig. 9. For the delay , the maximum and minimum widths corresponding to and respectively are plotted.

For , which would correspond to unstable operation for the injection of an external signal, we observe an increase in the width of the oscillator signal as predicted by the model. However, we note that the model underestimates this effect. When feedback is performed in phase (), we observe a narrowing of the oscillator signal, in very good agreement with the model.

This effect is all the more pronounced as the delay is significant, as shown by the measurements carried out for in-phase feedback with a delay of , which allows a considerable reduction in the linewidth of the oscillator. Here again, we note the very good agreement with the model.

It can be noted that the structure of the self-injected oscillator in Fig. 14 is comparable to that of an opto-electronic oscillator (OEO). Here we observe the effect of increasing loop length on the spectral purity of the OEO [38, 39, 40].

In order to illustrate the interest of self-injection for the stability of the oscillator operation, Fig. 15 compares the evolution of the width of the oscillator emission line as a function of the re-injected power for two values of the MLLD supply current.

For , a very stable operation of the free MLLD is obtained, leading to a minimum width of 318 Hz of the beating of all modes on the photodiode (Fig. 2(c)). The correlation of the optical modes of the comb is then maximum. On the contrary, for , a doubling of the beating signal on the photodiode is observed, corresponding to the coexistence of two combs with different repetition rates (Fig. 2(d)).

In the first case, self-injection only allows a very slight improvement in the width of the beat. In the second case, we observe that self-injection leads to a very significant improvement in the stability of the comb. In this case, the beat has only one component whose width is reduced from 600 kHz to 20 kHz.

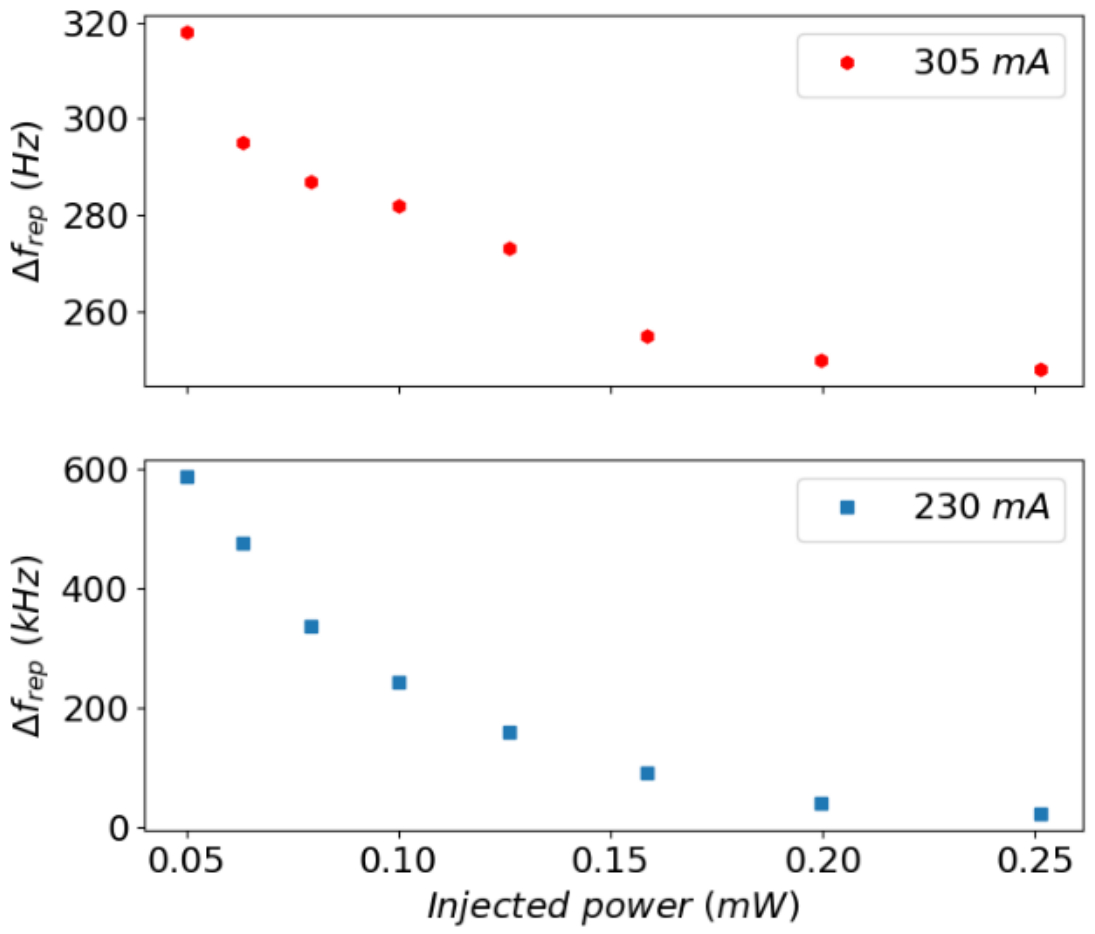

Fig. 15. Evolution of the width of the emission line vs. the reinjected power for the loop delay of 270 ns.
Note the stabilizing effect of self-injection on the MLLD repetition rate, especially in the case of unstable comb operation in free running regime (bottom curve).

From a practical standpoint, it is important to emphasize the difficulty of achieving delays of several tens of µs in devices, as fiber coils are cumbersome and sensitive to the environment. However, these latest results obtained for a delay of 270 ns, i.e., without adding a fiber coil, suggest that auto-injection could be used in practice to improve comb stability.

## V. CONCLUSION

We presented a study on electrical injection locking for the stabilization of mode-locked laser diodes (MLLD). These compact frequency combs are particularly interesting for embedded metrology applications and precision measurements. They can be injected both optically and electrically by stable oscillators to achieve a complete stabilization of the comb. They are compatible with CMOS and PIC technologies, which allows for complex and highly integrable architectures.

We have modelled the MLLD associated with a fast photodiode as an RF oscillator (ERFO). We have shown that Adler's approach accurately describes the experimentally observed characteristics of low-level electrical injection in terms of repetition rate stability and noise transfer between the external oscillator and the free oscillator.

We have investigated the electrical self-injection configuration in which the photodiode signal is fed back to the laser modulation input with a phase shift controlled by the length of the loop. We show that the ERFO model also describes this configuration and allows us to evaluate the possibilities offered in terms of comb stabilization, which means to a single comb corresponding to a unique narrow beatnote at .

We have demonstrated a remarkable effect of self-injection, which is again described by the ERFO model, showing that varying the length of the loop allows control of the repetition frequency of the injected comb, and therefore the frequency of its optical modes. This feature provides a new means of controlling the comb that could be used for its stabilization.

## APPENDIX 1: ADLER’S MODEL FOR INJECTION

Adler considers the case of a selective amplifier based on a resonant circuit centered at .and quality factor (Fig.A1(a)) [33]. The amplifier is assumed to be linear. Although in practice the amplitude of the oscillation is stabilized by the non-linearity of the gain.

The signal from the free (non-injected) oscillator is of the form . When an injection signal is superimposed on the amplifier input, the oscillator output signal becomes . We denote as the signal at the amplifier input. If the oscillator is locked to the injection signal, we have and . The three signals , and are then at the same frequency imposed by the injection signal which may be different from , the frequency of the non-injected free oscillator.

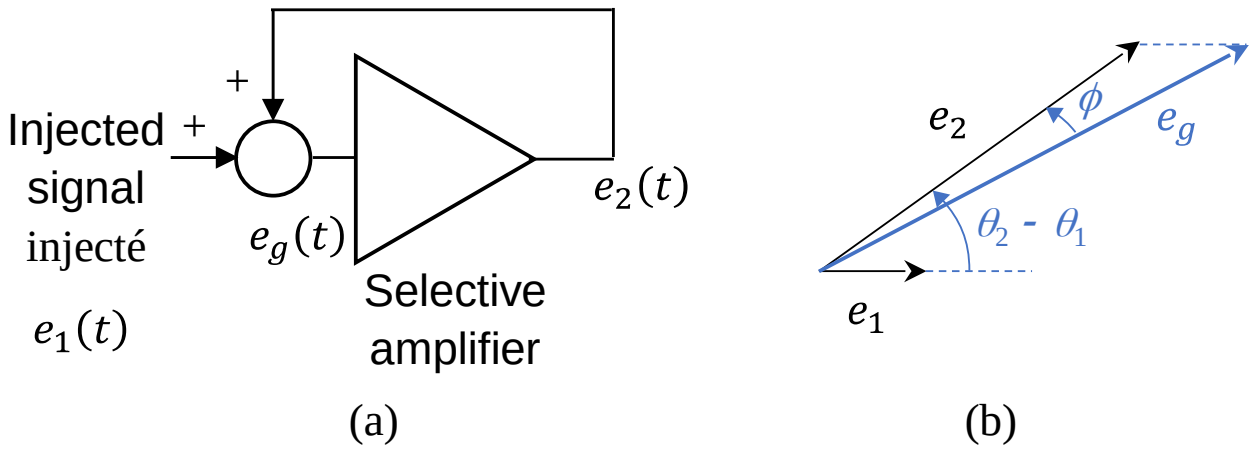

Fig. A1. The Adler model for injection.

(a) The oscillator consists of a selective feedback amplifier; the injection signal is superimposed on its input. (b) Representation of the signals in the setup of Fig. 1(a) as phasors. We took as the phase reference.

Adler's formula is obtained from the vector construction of Fig. A1(b) by making the following approximations:

- The frequency difference between the injection signal and the free oscillator is small compared to the bandwidth of the oscillator resonant circuit ();
- The amplitude of the injection signal is very small compared to that of the free oscillator ().

The first approximation makes it possible to linearize the phase shift imposed by the selective amplifier around its central frequency . The second has the consequence that the injection does not significantly modify the amplitude of the oscillator ().

By introducing these approximations into the analysis of the vector diagram in Fig. A1(b), the phase shift between the input and output of the amplifier remains small, we easily establish Adler's formula:

with,

If the oscillator is locked, and we have

Since , we see that represents half the width of the locking range.

We note that the Adler equation for the injected oscillator (A1) is formally equivalent to the equation of a 1st order PLL (without loop filter) [41], that is to say formed from a phase comparator defined by the equation

and a VCO characterized by the relationship

The locking range of the injected oscillator corresponds to the tracking range of this “equivalent PLL”. The study of the stability of the latter shows that the locking of the injected oscillator is stable for (to within 360°) (case shown in Fig. A1(b)), and unstable for (to within 360°).

The Adler Eq. (A1) is established in the case of weak injection () for which the injection does not significantly modify the amplitude of the oscillator (). The width of the locking band is then proportional to the injection power (Eq. (A2)).

Various approaches have extended the Adler model to the case of strong injection (). They show an evolution of the width of the locking range of the form where represents the injected power and the output power of the oscillator [42, 43, 44, 45].

## APPENDIX 2 : FREQUENCY OF SELF-INJECTED OSCILLATOR

The output signal of the photodetector of frequency is looped back to the modulation input of the MLLD with an attenuation and a delay which imposes the phase shift (Fig. 4(b))

By fixing and , we impose the output frequency of the oscillator . If the oscillator is locked, we deduce with, according to (A2),

If we choose a delay such that the frequency of the self-injected oscillator corresponds to its free frequency , we have according to (A8), , from which

with integer. From this situation, if we vary by , the frequency of the oscillator becomes with

The frequency variation corresponding to the delay variation is a solution to Eq. (A11) which is obtained by looking for the intersections between the graph of the function and the first diagonal .

We note that . As , is a quasi-periodic function of , with period corresponding to a variation of the phase shift equal to 360°. At each period of , the frequency of the injected oscillator describes the locking range . Depending on the value of the delay , we can have one or more solutions.

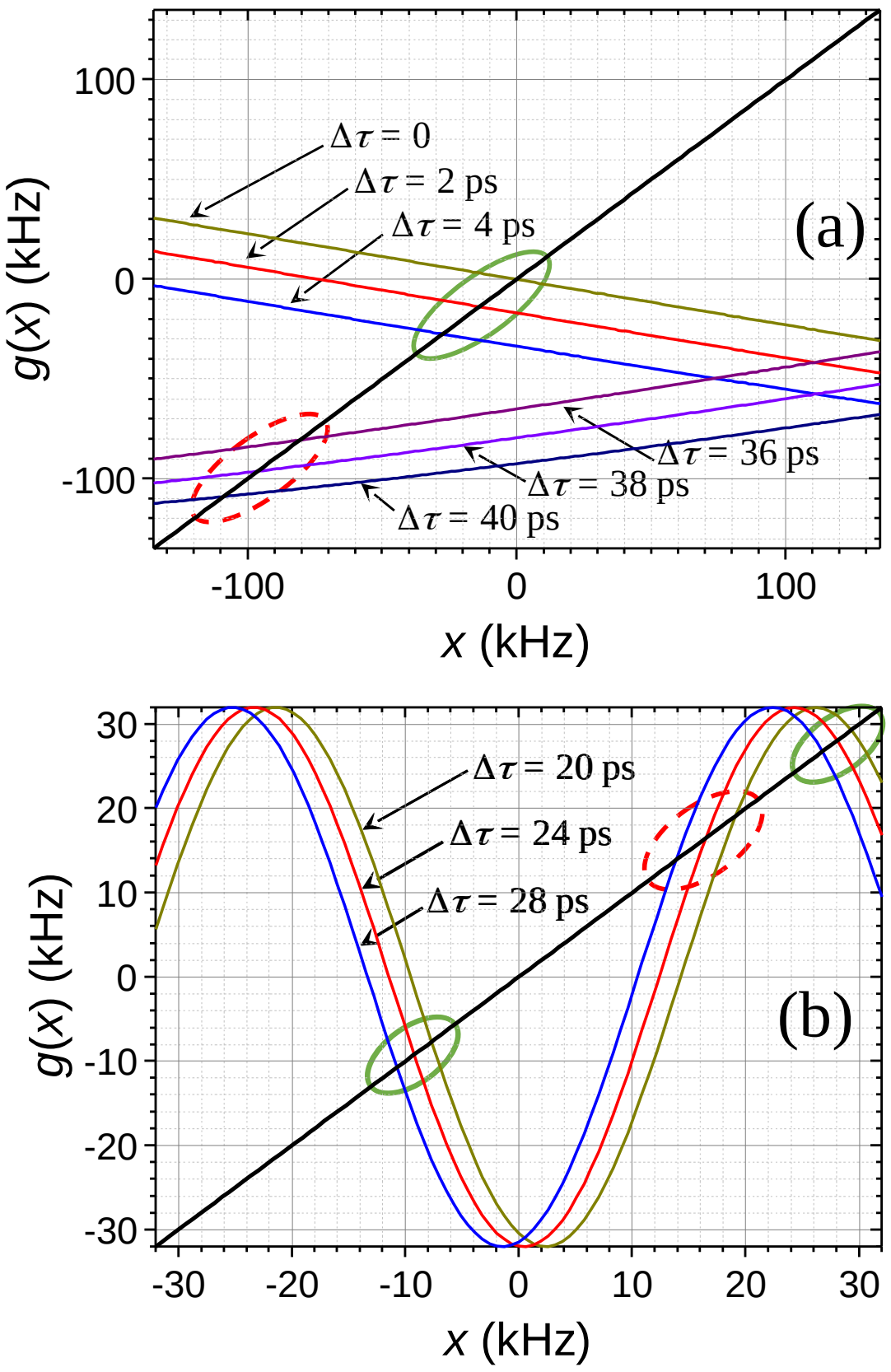

Fig. A2. Oscillator self-injection for two loop lengths.
The frequency variation corresponding to the delay variation is obtained from the intersection between the function g(x) (Eq. A12) and the first diagonal (see text).
(a) and ; (b) and .
The curves in (a) and (b) are plotted for various values of the delay . In (a), there is only one intersection, whereas in (b) there are three intersections. The intersections circled in red dashed line correspond to operating points that would be unstable for the injection of an external signal, and those circled in solid green line correspond to operating points that would be stable.

Fig. A2 shows the geometric loci for , (Fig. A2(a)) and , (Fig. A2(b)), corresponding to our self-injection experiments described in Sect. IV. In the first situation, equation (A11) has only one solution for a given delay and we obtain the evolution of as a function of given by the lines in Fig. 6(a). In the second case, there are several possible values of the frequency shift for the same phase shift (the same delay ) and we find the lines of Fig. 6(b).

We saw that the stability of the oscillator injected by an external signal depends on the slope of the characteristic (stable for a positive slope and unstable for a negative slope). It follows that depending on the value of the delay , the intersections between and the first diagonal correspond to stable operating points of the injected oscillator when the intersection takes place on the decreasing part of and unstable operating points otherwise. Different situations are shown in Fig. A2(a) and Fig. A2(b) for different values of the delay . The intersections that would correspond to a stable operation of the oscillator injected by an external signal are surrounded in solid green line and those that would correspond to an unstable operation are surrounded in dashed red line. The corresponding parts of the evolution curves of as a function of are respectively solid green and dashed red lines in Fig. 6(a) and Fig. 6(b).

## ACKNOWLEDGMENTW

The authors warmly thank A. Shen and F. Van-Dijk from GIE III-V Laboratory for providing the QD-MLLD sources.

They also thank O. Lopez, E. Cantin, and A. Amy-Klein at LPL and P.-E. Pottie and R. Letargat at LNE-LTE, for ensuring the frequency reference distribution at 1542 nm and 10 MHz (ANR Equipex REFIMEVE +ANR-11- EQPX-0039).

They finally thank F. Wiotte, H. Mouhamad, L. Malinge and M. Goncalves, A. Kaladjian for electronics and mechanics daily supports.

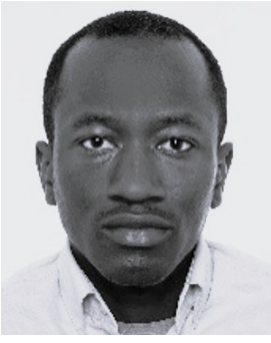

**Mamadou Faye** received his Master Degree in applied physics and engineering from Université de Lorraine in Metz, France in 2021. He is currently a PhD Student at Laboratoire de Physique des Laser from Université Sorbonne Paris Nord and is working on the stabilization of a semiconductor optical frequency comb.

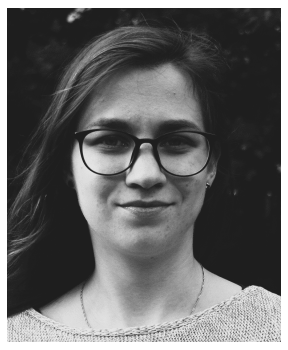

**Tatiana Steshchenko** was born in Russia. Has received a M.Sc. degree in quantum optics from Novosibirsk State University, an engineer degree from Institute d'Optique Graduate School, Palaiseau in 2020 and a PhD in Physics in 2024 from Sorbonne Paris Nord University, France. She is currently a PostDoc researcher on quantum thermometry at LKB.

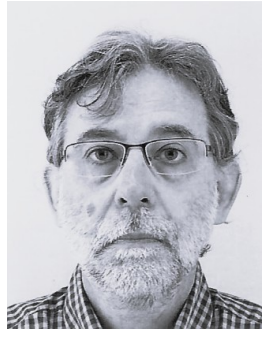

**Frédéric Du-Burck** was born in France in 1960. He received his engineering degree from ENSI Caen, France, in 1982. He received the PhD degree from the University Paris 12, Créteil, France, in 1988. His thesis focused on the use of ultrasound attenuation in porous media for biomedical applications. Since 1991, he has been teaching physics and electronics at the University Sorbonne Paris Nord, Villetaneuse, France, where he joined the Laboratoire de Physique des Lasers. He conducted research in the field of high-resolution laser spectroscopy and laser stabilization, and more recently in the frequency stabilization of semiconductor frequency combs by optical injection for embedded metrology applications. He is now professor emeritus.

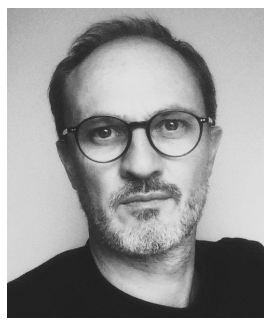

**Vincent Roncin** is currently Senior Lecturer at University Sorbonne-Paris-Nord (formely Univ. Paris 13). He received the Ph.D degree in Physics from the University of Rennes, France, in 2004 and the French Habilitation à Diriger des Recherches (HDR), qualifying him to supervise doctoral research in 2019.

Vincent Roncin initially worked as a research engineer on several projects related to optical functions for telecommunications, in particular mode-locked laser diodes based on Quantum-Dash structures. In 2009, he joined the Laser Physics Laboratory to work on the transfer of metrological references via optical fiber. He is currently head of the Embedded Metrology team and coordinator of several research projects with leading French industrial partners in the field of quantum photonics. His research focuses on the study of semiconductor-based metrological frequency combs and the limitations associated with the use of photonics to create compact, embedded devices for precision measurements. This involves the creation of references and devices that enable the transfer of their stability over wide wavelength ranges.